\documentclass[journal]{IEEEtran}
\usepackage{amsmath,graphicx,booktabs,url}
\usepackage[hidelinks,bookmarks=true]{hyperref}
\newcommand{\nPCVCL}{0.8}
\newcommand{\nCODELIM}{174}
\newcommand{\nPCV}{0.93}
\newcommand{\nPCVPI}{6.2}
\newcommand{\nPCVGE}{2.8}
\newcommand{\nPCVLE}{1.4}
\newcommand{\nPCVREF}{1.2}
\newcommand{\nPCVTW}{2.1}
\newcommand{\nGAIN}{11}
\newcommand{\nNS}{20}
\newcommand{\nMVPI}{35}
\newcommand{\nMVOU}{1.9}
\newcommand{\nSLPI}{80}
\newcommand{\nCOST}{1.9}

\newcommand{\nCODENO}{1527}
\newcommand{\nWEAK}{around 10}
\newcommand{\nPCVATT}{1.3}
\newcommand{\nCONC}{In simulation, the median PCV during jamming is 0.93~mm, while the uncalibrated reference beam already has a PCV of 1.2~mm without jamming.}

\title{Phase-Center-Constrained Beamforming for Jammer Suppression without Known Antenna Elements}
\author{Jan~Steckel%
\thanks{J. Steckel is with Cosys-Lab, University of Antwerp, Antwerp, Belgium (e-mail: jan.steckel@uantwerpen.be).}}
\begin{document}
\bstctlcite{ctl}
\maketitle

\begin{abstract}
High-precision satellite navigation requires that an antenna receives all satellites in the same point, called the phase center. An antenna array can suppress strong jammers, but this moves the phase center, and makes it different for each direction. Our earlier phase-center-constrained beamforming method reduces this effect numerically when the antenna elements are known. In this paper, we extend this method to strong wideband jammers and to unknown elements. The array learns from the satellites how it receives them. One set of weights then suppresses the jammers, while the carrier phase and the code delay of each satellite are constrained to a tolerance. We show that this is a convex problem, which also maximizes the signal quality of the weakest satellite within these tolerances. In simulation, the phase center variation during jamming is \nPCV{}~mm, compared to \nPCVPI{}~mm for power inversion, and the weakest satellite is \nGAIN{}~dB stronger. The single output of the array can be connected to a normal receiver.
\end{abstract}


\section{Introduction}
\IEEEPARstart{H}{igh-precision} GNSS (Global Navigation Satellite System) receivers measure the distance to each satellite using the phase of the carrier. These distances refer to the phase center of the antenna \cite{kunyszAntennaPhaseCenter2010a}. Ideally, the phase center is one physical point, which is the same for the satellites in all directions. For a real antenna, this point is described by a Phase Center Offset (PCO), and by a Phase Center Variation (PCV) over direction. A constant PCO can be corrected easily. A PCV, or a PCO that changes over time, directly leads to errors in the position.

Antenna arrays protect a receiver against jammers by placing nulls in their directions \cite{treesOptimumArrayProcessing2002}, and the nulls become deeper for wideband jammers when a tapped delay line is added to each element \cite{frostAlgorithmLinearlyConstrained1972,fanteWidebandCancellationInterference2000}. However, the weights change when the jammers move, and the phase center changes with them. We proposed Phase-Center-Constrained Beamforming (PCCB) in \cite{steckelPhaseCenterConstrainedBeamforming2025}, which searches for weights that minimize the PCO. This method has three limitations. First, it needs the response of each antenna element, which requires measurements in an anechoic chamber. Second, the result depends on the initialization. Third, it calculates one beam for one direction, with nulls in directions that must be given.

Other methods preserve the phase when the array response is known \cite{obrienOptimalAdaptiveFiltering2010,obrienMitigationAdaptiveAntenna2011}, or learn this response from the satellites \cite{seoRealTimeCapableSoftwareDefined2011,xuTwoStepBeamForming2016,tianCarrierPhaseBias2020,anBeidouReceiverBased2024}. These methods form a separate beam for each satellite, which needs a receiver that processes all elements. Most existing receivers have only one antenna input, and need a single set of weights for all satellites. Power inversion provides this, but does not control the phase \cite{bambergEnablingRTKPositioning2023}. Symmetric arrays and constraints on the weights reduce this problem \cite{daneshmandMillimetreLevelAccuracy2016,yangNewBlindAntiJamming2022,wangDistortionlessCarrierPhase2024}. In \cite{zarowskiDistortionlessMeanPhase2017}, the gain and phase of each satellite are fixed in a single filter using a model of the array, which limits the number of satellites to the number of elements.

In this paper, we extend our previous PCCB method \cite{steckelPhaseCenterConstrainedBeamforming2025} to overcome these limitations. Our contributions are threefold. First, we replace the element patterns by vectors that the array measures itself from the satellites. Second, we derive one set of weights that suppresses strong jammers, and that limits the change of the carrier phase and the code delay for all satellites at the same time. This problem is convex, in contrast to the nonlinear optimization problem in PCCB. Third, we propose a simple outdoor calibration with a second antenna, which reduces the PCV of the array itself.

\section{One Phase Center for all Satellites}
Let $\vec{u}_i$ be the unit vector toward satellite $i$, and $k = 2 \cdot \pi / \lambda$ the wavenumber for wavelength $\lambda$. We describe the measured carrier phase, apart from the distance to the satellite, as follows:
\begin{equation}
\phi_i = k \cdot \vec{u}_i^{\,T} \cdot \vec{P}_c + b + \epsilon_i
\label{eq:pc}
\end{equation}
with $\vec{P}_c$ the PCO as in PCCB, $b$ a term that is equal for all satellites, and $\epsilon_i$ the PCV in direction $\vec{u}_i$. These three terms have a different influence on the receiver. Indeed, a receiver estimates its position and clock from equations with the same form as equation \ref{eq:pc}. Therefore, a constant $\vec{P}_c$ only shifts the estimated position by a fixed distance, which can be corrected once, and $b$ is absorbed by the clock. However, when $\vec{P}_c$ changes during jamming, this looks like a movement of the receiver. The PCV is different for each satellite, and leads to position errors that depend on which satellites are used.

Our goal is therefore to have a small $\epsilon_i$ for all satellites, and a $\vec{P}_c$ that does not change during jamming. To achieve this, our method limits the phase error of each satellite directly, and does not need to know $\vec{P}_c$ and $b$. We only calculate them afterwards to evaluate our simulations, using a least-squares fit to the phases of all satellites. For a real array that does not move, changes of $\vec{P}_c$ and $\epsilon_i$ can be calculated from the satellite phases in the same way. The constant part of $\vec{P}_c$ looks the same as a different position of the array, but both can be separated by rotating the array around a fixed point.

The array has $N$ elements with $L$ taps, and weights $w$ with dimensions $[NL \times 1]$. Let $x(t)$ be the vector with the signals of all elements and taps, and $c_i(t)$ the code of satellite $i$. The receiver correlates these signals over a time $T_c$:
\begin{equation}
z_i(\tau) = \frac{1}{T_c} \int_{T_c} x(t) \cdot c_i^*(t - \tau) \, dt
\label{eq:z}
\end{equation}
with $\tau$ the code delay relative to the tracked delay, and with the Doppler frequency and data bits removed. The output of the array for this satellite is then $w^H \cdot z_i(\tau)$. The vector $z_i$ includes the element patterns, the mutual coupling and the receiver channels. We therefore do not need to know these separately.

\section{Derivation of the Extended PCCB Algorithm}
We first define how the array should behave, using a reference beam $q_i$. This is the average over all elements after alignment with their positions $\vec{p}_n$, using only the center tap:
\begin{equation}
q_i(n) = \frac{1}{N} \cdot e^{j \cdot k \cdot \vec{u}_i^{\,T} \cdot \vec{p}_n}
\label{eq:q}
\end{equation}
The positions are relative to the midpoint of the array, so that the phase center of this beam lies close to the midpoint. We scale each measured vector with the output of the reference beam:
\begin{equation}
t_i(\tau) = \frac{z_i(\tau)}{q_i^H \cdot z_i(0)} \cdot e^{j \cdot \psi_i}
\label{eq:t}
\end{equation}
which also removes the unknown phase of the satellite signal. The angle $\psi_i$ is a correction for the PCV of the reference beam itself, which we explain in section \ref{sec:learn}. The phase of $w^H \cdot t_i(0)$ is now the error of the carrier phase.

\subsection{Phase and Gain Constraints}
We limit the phase error of each satellite to a tolerance $\delta$, and require a minimum gain:
\begin{equation}
\begin{aligned}
\Re\{w^H \cdot t_i(0)\} &\geq 1 / \beta_i \\
\big|\Im\{w^H \cdot t_i(0)\}\big| &\leq \tan(\delta) \cdot \Re\{w^H \cdot t_i(0)\}
\end{aligned}
\label{eq:phase}
\end{equation}
with $\Re\{\}$ and $\Im\{\}$ the real and imaginary part, and $\beta_i$ the amplitude of satellite $i$ in the output of the reference beam before jamming. Without a phase constraint, finding the weights that maximize the lowest signal quality is a problem from multicast communication, which is not convex \cite{sidiropoulosTransmitBeamformingPhysicalLayer2006}. The constraints in equation \ref{eq:phase} are linear in the real and imaginary part of $w$. Limiting the phase therefore makes the problem easier. Similar constraints are used in robust beamforming \cite{vorobyovRobustAdaptiveBeamforming2003} and to design transmit beams \cite{masourosExploitingKnownInterference2015}.

\subsection{Code Delay Constraints}
The code delay is measured from the difference between an early and a late correlator at $\pm \tau_1$. We want this difference to remain equal to that of the reference beam:
\begin{equation}
\begin{aligned}
d_i &= t_i(-\tau_1) - t_i(\tau_1) \\
e_i &= d_i - r_i \cdot t_i(0) \\
\big|\Re\{w^H \cdot e_i\}\big| &\leq \varepsilon \cdot \Re\{w^H \cdot t_i(0)\}
\end{aligned}
\label{eq:code}
\end{equation}
with $r_i = \Re\{q_i^H \cdot d_i\}$ for $\psi_i = 0$ the value of the reference beam. The tolerance $\varepsilon$ follows from the allowed change of the code delay and the slope of the correlation function. These constraints are linear as well.

\subsection{Calculating the Weights}
We minimize the output power, with $R_{xx}$ the covariance matrix of the received signals:
\begin{equation}
\min_w \; w^H \cdot R_{xx} \cdot w \quad \text{s.t. equations \ref{eq:phase} and \ref{eq:code} for all $i$}
\label{eq:prob}
\end{equation}
This is a convex quadratic problem without local minima. Because the lowest gain is fixed, minimizing the output power maximizes the lowest Signal-to-Interference-plus-Noise Ratio (SINR) that these constraints allow, as long as noise and jammers dominate the output. The power term replaces the energy term of PCCB, and places the nulls without knowing the directions of the jammers. Using the Cholesky factor of $R_{xx}$, the problem becomes a least distance problem, which we solve with non-negative least squares \cite{lawsonSolvingLeastSquares1974}. This ends after a finite number of steps, and needs no initialization. Because a small tolerance $\delta$ leaves fewer degrees of freedom for the jammers, we calculate the weights for a few tolerances, and select the smallest one that costs at most 2~dB for the weakest satellite compared to the largest one. This cost follows from the minimum output power.

\begin{figure*}[t]
\centering
\includegraphics[width=\linewidth]{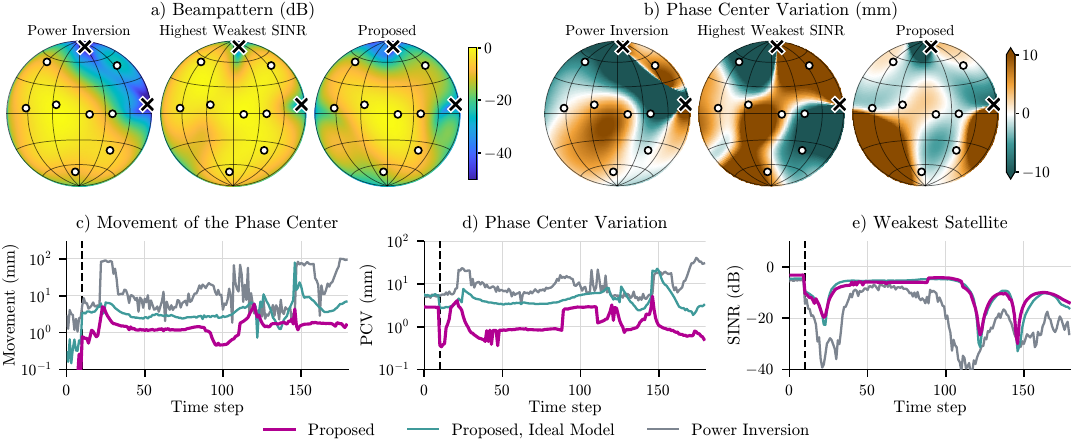}
\caption{Simulation of the Phase Center during Jamming. Panel a) shows the beampatterns, and panel b) shows the PCV for each direction after removing the PCO (clipped at 10~mm), both using a Lambert Azimuthal Equal Area projection. The crosses are the jammers, and the dots are the satellites. For the proposed method, the phase variation is moved to directions without satellites. We show the scene that is closest to the medians in table \ref{tab:results}. Panels c) to e) show another scene over time, in which the two jammers start at the dashed line and move by 1.5 and 1 degrees for each step. The weights are calculated again at each step. Panel c) shows the distance between the PCO and its position before jamming, panel d) shows the PCV over the 8 satellites, and panel e) shows the SINR of the weakest satellite. The largest errors of the proposed method occur when the weakest satellite is suppressed together with a jammer.}
\label{fig:jam}
\end{figure*}

\section{Learning from the Satellites}
\label{sec:learn}
The vectors $z_i$ cannot be measured during strong jamming, and are therefore learned before it. We collect them over many satellite passes, remove the geometric phase, and fit the result with polynomials of order 6 in the components of $\vec{u}$. This linear least-squares fit averages the errors caused by multipath. We then take the average with the last vector of each satellite, after correcting its geometric phase for the motion of the satellite. Learning from satellites is not new \cite{seoRealTimeCapableSoftwareDefined2011,tianCarrierPhaseBias2020}, but we store the response over all taps and at several code delays, so that the receiver channels do not need to be equalized.

The array cannot measure the PCV of its own reference beam, because it cannot be separated from the phase of the satellite signal. We propose to measure it once outdoors, using a second antenna nearby. The difference of the carrier phase between both antennas contains the baseline and the PCV. Because we allow a constant PCO, the baseline does not need to be known. It is estimated together with the PCO, and the remaining phase is the correction $\psi_i$. The PCV of the second antenna remains as an error. With a known position of the second antenna, the PCO can be moved to the midpoint of the array.

\section{Validation in Simulation}
We simulated a square array of 9 elements with 7~cm spacing at 1575.42~MHz, with 5 taps at 25~MHz. Each element also receives waves that are re-radiated by the other elements and by the edge of the ground plane, scaled to a Root-Mean-Square (RMS) mismatch of 20\%. This is not a full-wave simulation. The channels have a ripple of 3\% RMS over frequency. Each scene has 8 satellites at least 10 degrees above the plane of the array, with a carrier-to-noise density of 45~dB-Hz and a chip rate of 10.23~MHz. Two jammers with a bandwidth of 20~MHz are placed 2 to 12 degrees above this plane, with a power of 50~dB above the noise. Each satellite signal contains a reflection with an amplitude of 5\% and a delay of up to 0.5 chips. The covariance matrix is estimated from 4000 snapshots. The attitude has an error of 0.5 degrees RMS for each axis, which is drawn independently for learning, calibration and jamming. We learn from 1500 directions with a correlation time of 1~s, and the satellites move by 5 degrees after the last measurement. The second antenna for the calibration has a PCV of 0.5~mm RMS, and receives its own noise and reflections. The phase tolerance is selected from 0.5, 1, 2 and 5 degrees, and the code delay tolerance is 100~mm with $\tau_1$ equal to 0.25 chips.

We compare with power inversion, with the same method for symmetric weights \cite{daneshmandMillimetreLevelAccuracy2016}, with weights that fix the gain and phase of each satellite, which is our simplified version of \cite{zarowskiDistortionlessMeanPhase2017}, and with the highest SINR of the weakest satellite without a phase constraint. The latter is found with a local search, and has arbitrary phases. We also use our method with an ideal model of the elements. The PCO and PCV are calculated from the direct signals, relative to an ideal antenna in the midpoint of the array. The PCV is the RMS value over the satellites. Symmetric weights can flip the sign of a signal, which we do not count as an error. For the code delay, we show the RMS change without the common part. The SINR is calculated after correlation, relative to an ideal element.

\begin{table}[t]
\centering
\caption{Simulated Phase Center, Code Delay and Signal Quality during Jamming (Medians over 60 Scenes)}
\label{tab:results}
\setlength{\tabcolsep}{1.7pt}
\footnotesize
\begin{tabular}{lccccc}
\toprule
& PCV & PCV & PCO & Code & Weakest \\
& (mm) & 95\% & (mm) & (mm) & SINR (dB) \\
\midrule
Power inversion & 6.21 & 26.8 & 14.6 & 661 & $-19.4$ \\
Symmetric power inversion & 7.04 & 18.2 & 13.5 & 1141 & $-22.3$ \\
Fixed gain and phase, ideal model & 6.06 & 27.9 & 19.2 & 4905 & $-36.9$ \\
Highest weakest SINR & -- & -- & -- & 819 & $-3.5$ \\
Proposed, ideal model & 2.78 & 6.9 & 7.4 & 301 & $-8.5$ \\
Proposed, learned & 1.40 & 2.3 & 2.4 & 157 & $-8.1$ \\
\textbf{Proposed, learned + calibrated} & \textbf{0.93} & \textbf{2.4} & \textbf{2.3} & \textbf{167} & $\mathbf{-8.2}$ \\
\midrule
One beam for each satellite & 0.58 & 1.1 & 1.8 & 48 & $-0.9$ \\
\bottomrule
\end{tabular}

\end{table}

\begin{figure*}[t]
\centering
\includegraphics[width=\linewidth]{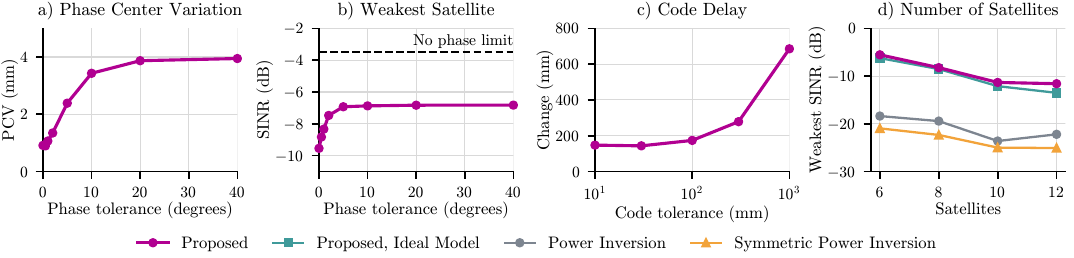}
\caption{Simulation of the Influence of the Tolerances and the Number of Satellites (Medians over 60 Scenes). Panels a) and b) show that a tighter phase tolerance decreases the PCV, but also the SINR of the weakest satellite. Panel c) shows the change of the code delay, and panel d) the SINR for more satellites.}
\label{fig:trade}
\end{figure*}

\subsection{Phase Center during Jamming}
The results are shown in table \ref{tab:results}. Power inversion has a median PCV of \nPCVPI{}~mm, and strongly suppresses the weakest satellite. Fixing 8 satellites and suppressing 2 jammers needs more than the 9 spatial degrees of freedom, and the signals are lost. With an ideal model of the elements, our method reaches a PCV of \nPCVGE{}~mm. Learned vectors reduce this to \nPCVLE{}~mm, and the calibration of the reference beam reduces it further to \nPCV{}~mm. Without jammers, the reference beam has a PCV of \nPCVREF{}~mm before calibration, and our method reaches \nPCVCL{}~mm after calibration. The SINR of the weakest satellite is \nGAIN{}~dB higher than for power inversion. When the attitude error increases from 0.5 to 2 degrees, the median PCV becomes \nPCVATT{}~mm.

As shown in figure \ref{fig:jam}, panel b), each method has directions in which the phase changes quickly. Our constraints move these away from the satellites. The last row of table \ref{tab:results} shows a separate beam for each satellite, which needs a receiver that processes all elements.

In figure \ref{fig:jam}, panels c) to e), we show one scene with moving jammers. Over \nNS{} of these scenes, the phase center moves by \nMVPI{}~mm RMS for power inversion, and by \nMVOU{}~mm for the proposed method. The carrier phase jumps by more than 90 degrees between two steps in \nSLPI{}\% of the scenes for power inversion. This did not occur for our method.

\subsection{Choice of the Tolerances}
As shown in figure \ref{fig:trade}, a tighter phase tolerance reduces the PCV, and costs \nCOST{}~dB for the weakest satellite between 5 and 0.5 degrees. Below 0.5 degrees, the PCV hardly improves, because the errors of the learned vectors become dominant. Limiting the code delay changes the SINR by less than 0.1~dB. Without this limit and with a phase tolerance of 0.5 degrees, the median change is \nCODENO{}~mm instead of \nCODELIM{}~mm. It stays above the tolerance because of the errors of the learned vectors. Our method also works with more satellites than elements, as shown in panel d). With 12 satellites, the selected tolerances are larger and the PCV becomes \nPCVTW{}~mm.

\section{Discussion and Conclusion}
In this paper, we have extended PCCB to strong wideband jammers and unknown antenna elements. A convex problem yields one set of weights that keeps the phase center in place for all satellites. \nCONC{} The small constant PCO that remains only shifts the estimated position.

Our approach has several limitations. First, a period without jamming is needed to learn, the channels must not change afterwards, and the element positions and an approximate attitude must be known. Second, the PCV is only controlled in the directions of the tracked satellites. Third, the signals are weaker than with one beam for each satellite, and with 12 satellites or 3 jammers \nWEAK{}\% of the satellites are more than 15~dB weaker than with a single element. Finally, we simulated the correlator outputs, without tracking loops. In future research, we will validate the approach with recordings of a real antenna array, using a position solution based on the carrier phase.

\section*{Acknowledgment}
The AI systems Claude Opus and Claude Fable \cite{anthropicClaude2026} were used for all sections of this paper. They were used to develop and implement the algorithms and the simulations, to make the figures and the supplementary video, to search for related work, and to write the first draft and the revisions of the text, based on the aims and the review comments of the author. The author takes full responsibility for the content.

\bibliographystyle{IEEEtran}
\bibliography{references}
\end{document}